\documentclass{aa}

\usepackage{graphicx}
\graphicspath{{./images/}}
\usepackage{txfonts}
\usepackage{placeins}
\usepackage{stfloats}
\usepackage{hyperref}
\usepackage{orcidlink}

\begin{document}

\title{Forecasting the total and habitable zone exoplanet yield for the PLATO mission}
\titlerunning{Forecasting the PLATO exoplanet yield}
\authorrunning{M. G. Albanese et al.}

\author{M. G. Albanese\inst{1,2}\fnmsep\thanks{Corresponding author:\\ \email{mariagrazia.albanese@uniroma1.it}}\,\orcidlink{0009-0008-6727-3827}
\and R. M. Ienco\inst{3}\,\orcidlink{0000-0002-3774-3583}
\and G. Covone\inst{3,4,5,6}\,\orcidlink{0000-0002-2553-096X}
\and D. Esposito\inst{7}\,\orcidlink{0009-0003-1909-6874}
\and A. G. Gaudio\inst{4,7}\,\orcidlink{0009-0000-0612-9006}
\and V. Nascimbeni\inst{9,10}\,\orcidlink{0000-0001-9770-1214}
\and I. Pagano\inst{12}\,\orcidlink{0000-0001-9573-4928}
\and G. Piotto\inst{10,11,9}\,\orcidlink{0000-0002-9937-6387}
\and V. Saggese\inst{8}\,\orcidlink{0009-0000-9738-0641}
\and A. Balbi\inst{2}\,\orcidlink{0000-0002-3929-6932}}
\institute{Dipartimento di Fisica, Sapienza Università di Roma, Piazzale Aldo Moro 5, 00185 Roma, Italy
\and Dipartimento di Fisica, Università degli Studi di Roma Tor Vergata, Via della Ricerca Scientifica, 00133 Roma, Italy
\and Dipartimento di Fisica ``Ettore Pancini'', Università degli Studi di Napoli Federico II, Via Cinthia 21, 80126 Napoli, Italy
\and Istituto Nazionale di Fisica Nucleare (INFN), Sezione di Napoli, Via Cinthia 6, 80126 Napoli, Italy
\and INAF -- Osservatorio Astronomico di Capodimonte, Salita Moiariello 16, 80131 Napoli, Italy
\and Fondazione Istituto per la Diffusione e la Valorizzazione della Cultura Scientifica (IDIS) -- Città della Scienza, Via Coroglio 57/104, 80124 Napoli, Italy
\and Scuola Superiore Meridionale, Via Mezzocannone 4, 80134 Napoli, Italy
\and INAF -- Istituto di Astrofisica e Planetologia Spaziali (IAPS), Via del Fosso del Cavaliere 100, 00133 Roma, Italy
\and INAF -- Osservatorio Astronomico di Padova, Vicolo dell'Osservatorio 5, 35122 Padova, Italy
\and Centro di Ateneo di Studi e Attività Spaziali ``Giuseppe Colombo'' (CISAS), Università degli Studi di Padova, Via Venezia 1, 35131 Padova, Italy
\and Dipartimento di Fisica e Astronomia ``Galileo Galilei'', Università degli Studi di Padova, Vicolo dell'Osservatorio 3, 35122 Padova, Italy
\and INAF -- Osservatorio Astrofisico di Catania, Via S. Sofia 78, 95123 Catania, Italy}

\date{Received 5 October 2026 / Accepted 14 December 2026}

\abstract
{The PLATO mission will monitor hundreds of thousands of stars, making quantitative yield estimates essential for optimizing observing strategies and constraining planet-formation models.}
{We update the expected PLATO yield for the full exoplanet population and for small planets ($R_p < 2\,R_\oplus$) in the conservative habitable zone (HZ), and assess its dependence on observing strategy.}
{We selected F-, G-, K-, and M-type targets in magnitude bins centered up to $V = 16$\,mag from the PLATO Input Catalog in the nominal Long-duration Observing Phase field at South. We assigned mass-matched New Generation Planet Population Synthesis populations for $0.3$, $0.5$, $0.7$, and $1.0\,M_\odot$ stars. Detectability includes geometric transit probability, at least two observed transits, target-dependent photometric noise, and a signal-to-noise ratio $\geq 6$. HZ boundaries were computed for each target. We compared the 2+2-year, 3+1-year, and continuous 4-year strategies.}
{The 3+1-year strategy gives the largest total yield, with $72\,420 \pm 270$ expected detections, compared with $33\,870 \pm 180$ for 2+2-year and $19\,090 \pm 140$ for the continuous 4-year pointing. The yield is dominated by short-period Neptunes, super-Earths, and Earth-sized planets. For small HZ planets, the 2+2-year strategy gives the highest nominal yield, $102 \pm 10$, compared with $85.2 \pm 9.2$ and $84.8 \pm 9.2$ for the 3+1-year and 4-year strategies. M dwarfs provide most Earth-sized and sub-Earth HZ detections. For G-type hosts and planets with $0.75 \leq R_p < 2\,R_\oplus$, the continuous 4-year strategy gives the largest yield, $21.0 \pm 4.6$.}
{The strategies favor complementary objectives. The 3+1-year strategy maximizes the total yield. The 2+2-year strategy combines two independent 2-year fields, broadening sky coverage while preserving multi-year monitoring and potentially facilitating follow-up from both hemispheres. The continuous 4-year pointing provides the longest uninterrupted baseline and the largest yield of terrestrial-sized HZ planets around G-type stars. This analysis provides a quantitative basis for PLATO observing strategy planning and follow-up prioritization.}


\maketitle
\nolinenumbers

\section{Introduction}

The statistical study of exoplanet populations provides a powerful tool to test and refine theories of planet formation and evolution. Following the legacy of pioneering missions such as \textit{Kepler} and the Transiting Exoplanet Survey Satellite (TESS), which demonstrated the abundance of planets and revealed the diversity of planetary system architectures~\citep{MayorQueloz1995, Borucki2010, Ricker2014, Dressing2015, Sabotta2021}, a major next step is to characterize Earth-sized planets in the habitable zones (HZs) of solar-like stars. Despite previous discoveries, significant uncertainties remain in planetary demographics because of detection-efficiency limits, false-positive contamination, and the faintness of many host stars~\citep{Fressin2013, Hsu2019, Bryson2021}.

The upcoming European Space Agency (ESA) PLAnetary Transits and Oscillations of stars (PLATO) mission addresses this context~\citep{RedBook2025}. PLATO is scheduled for launch in early 2027 and is designed to characterize small planets orbiting bright stars. The spacecraft will use 26 telescopes, including 24 Normal Cameras for science operations and 2 Fast Cameras for fine pointing and color information, to obtain high-precision, long-duration photometry over a field of view of $2132\,\mathrm{deg}^2$~\citep{Ragazzoni2016,Magrin2018}. End-to-end simulations with \texttt{PlatoSim} have demonstrated the capability of the mission to produce stable light curves~\citep{Jannsen2024}. However, the relatively large pixel scale ($15\,\mathrm{arcsec\,pixel}^{-1}$) increases the susceptibility to astrophysical false positives, in particular blended eclipsing binaries (BEBs) that can mimic shallow transits of small planets in the HZ~\citep{Bray2023, Bray2025}. Detecting such signals also requires mitigating instrumental noise and intrinsic stellar variability, especially for faint targets~\citep{Canocchi2023, Krenn2024}. These effects make well-defined signal-to-noise ratio ($\mathrm{S/N}$) thresholds important for separating planetary candidates from false-positive scenarios.

These observational constraints are closely linked to the operational flexibility of the mission. The nominal PLATO science phase is planned to last 4\,yr, with consumables allowing possible extensions up to 8.5\,yr. Several observing strategies are currently considered: a 2+2-year strategy, with two long-duration observing phases (LOPs) targeting the southern and northern hemispheres; a 3+1-year strategy, combining a three-year LOP with several shorter 2-month step-and-stare observing phases (SOPs); and a continuous 4-year pointing, focused on uninterrupted monitoring of a single field.

Accurate forecasts of the expected PLATO yield are therefore needed to inform operational choices, including the duration and distribution of long observing phases. Yield estimates have been developed since the early phases of the mission. The Definition Study Report~\citep{RedBook2017} suggested that PLATO could detect more than a thousand planets around bright stars, including several dozen Earth-sized planets in the HZ. Subsequent studies refined these estimates by exploring different assumptions on planet occurrence rates~\citep{Heller2022, RedBook2025, Cabrera2026}. Among them, \citet{Matuszewski2023} provided an important reference estimate by combining empirical occurrence rates derived from \textit{Kepler} data with theoretical predictions from the New Generation Planet Population Synthesis (NGPPS) model. However, their results were necessarily limited by the planetary models and stellar catalogs available at that time.

In particular, the theoretical NGPPS population used by \citet{Matuszewski2023} was based on a single $1.0\,M_{\odot}$ host-star model, which was applied uniformly to F, G, and K spectral types. They also sampled a random 5.15\% subset of an earlier all-sky version of the PLATO Input Catalog~\citep[PIC;][]{Montalto2021}, because the optimized PLATO pointing fields had not yet been finalized. As a result, M dwarfs, which are favorable targets for detecting small planets in the HZ with the transit method, were not included in their main analysis. In addition, expected detections of planets in the HZ were estimated statistically using representative stellar parameters and period ranges, rather than by computing the HZ boundaries of each target star.

In this paper, we use refined synthetic planetary populations and a recently updated version of the PIC, which includes characterized M dwarfs~\citep{Prisinzano2026}, to update the expected PLATO yield. We estimate both the total exoplanet yield and the yield of small planets ($R_p < 2\,R_\oplus$) in the HZ under different observing strategies. Our approach introduces four main improvements. First, we assign to each target a synthetic planetary population matched to its stellar mass bin, using models generated for $0.3$, $0.5$, $0.7$, and $1.0\,M_{\odot}$ stars. Second, we use the stellar distribution of the optimized Long-duration Observing Phase field at South (LOPS2) of PLATO, including F-, G-, K-, and M-type dwarfs in magnitude bins centered up to $V = 16$\,mag. Third, we include star-by-star photometric noise estimates computed for the specific field coverage. Fourth, we compute the HZ limits of each target from its effective temperature and luminosity. By comparing different observing strategies, we quantify how the total yield and the HZ yield depend on the adopted mission scenario and identify the stellar regimes most relevant for follow-up prioritization.

The paper is structured as follows. Section 2 describes the input datasets, including the synthetic planetary populations and the PIC sample. Section 3 presents the yield analysis, including the treatment of photometric noise, transit geometry, and the analytical derivation of the HZ. Section 4 presents the results for the 2+2-year, 3+1-year, and continuous 4-year observing scenarios. Section 5 discusses the broader implications of these results. Section 6 summarizes the conclusions. Additional figures and extended tables are provided in Appendix A.

\section{Input datasets}

We combined two input datasets: a synthetic planetary population and a stellar target sample. The planetary population describes the intrinsic distribution of planet radii and orbital periods for different stellar masses. The stellar sample defines the targets in the selected PLATO field and provides the stellar parameters and noise properties needed for the detectability calculation. These quantities include stellar mass, radius, effective temperature, luminosity, apparent magnitude, and photometric noise. We coupled each star to the synthetic planetary population corresponding to its stellar mass bin and applied the observational constraints described in Sect.~3. This framework allowed us to estimate the total expected yield and to identify the subset of small planets in the HZ.

\subsection{Synthetic planetary populations}

To model the underlying planetary demographics, we used synthetic populations from the NGPPS project, based on the Generation III Bern global model of planet formation and evolution~\citep{Emsenhuber2021a, Emsenhuber2021b, Burn2021}. This model follows the coupled processes of planetary growth and long-term dynamical and thermal evolution, from planetesimal accretion to gigayear timescales. It includes the structure and evolution of the gaseous protoplanetary disk, planetesimal and gas accretion, disk-driven orbital migration, and gravitational N-body interactions among multiple embryos. It also follows the subsequent cooling, contraction, atmospheric escape, and tidal evolution of the planets up to gigayear ages.

Synthetic populations were generated through large ensembles of Monte Carlo simulations. Each simulation was initialized with disk properties drawn from observations of protoplanetary disks. A set of planetary embryos was then placed in each disk, with the initial number of embryos affecting the final architecture of the resulting planetary systems.

We included four Bern model populations obtained from the publicly accessible Data and Analysis Center for Exoplanets (DACE) platform\footnote{\url{https://dace.unige.ch}}: NG75, NGM12, NGM11, and NGM14. These populations differ mainly in the mass of the central star, corresponding to $1.0$, $0.7$, $0.5$, and $0.3\,M_\odot$, respectively, with the $1.0\,M_\odot$ model being the highest-mass population considered. Figure~\ref{fig:ng75} in Appendix~A shows the NG75 population as an illustrative example. We used the $1.0\,M_\odot$ model as a reference case because solar-like stars represent a large fraction of our PLATO target sample. Each population consists of 1000 independent simulations of planetary systems, initialized with 50 embryos and evolved to 5\,Gyr.

The Bern models provide planetary masses, radii, and semi-major axes. Since transit detectability depends on planetary radius and orbital period, we converted semi-major axes into orbital periods using Kepler's third law and the stellar mass of each model. We retained the planetary radii directly provided by the synthetic populations.

We adopted the 5\,Gyr evolutionary snapshot for both physical and demographic reasons. Orbital architectures are expected to evolve only weakly after the early phase of dynamical instabilities~\citep{Emsenhuber2021a}. Planetary radii, however, can continue to evolve over gigayear timescales through thermal cooling, contraction, and atmospheric escape. These effects are especially relevant for gaseous and volatile-rich planets. Since the transit signal scales with the planet-to-star radius ratio, using a younger snapshot could overestimate the detectability of these planets. The 5\,Gyr snapshot therefore provides a conservative reference for the gaseous population, while having a limited impact on terrestrial planets, whose radii evolve only weakly over these timescales~\citep{Burn2021}. Although the ages of individual PLATO targets are not known a priori, and their determination is one of the mission goals, a mature main-sequence population is a reasonable reference for solar-neighborhood field stars.

The use of these publicly available, mass-dependent synthetic populations guided the classification of the stellar sample described in Sect.~2.2. We assigned each PLATO target to the planetary population corresponding to the closest stellar mass bin. This approach assumes that the adopted synthetic populations provide a representative description of planet demographics around stars of different masses. Under this assumption, they provide the physical input needed to estimate the total expected yield and the expected detections of small planets in the HZ.

\subsection{The PLATO Input Catalog}

Instead of relying on a statistical all-sky approximation, we based our stellar sample on the PIC target list in the selected field. We used the updated PIC version 2.2.0.1, by restricting the analysis to the LOPS2 field~\citep{Montalto2026,Nascimbeni2026}. This field is located in the southern celestial hemisphere and has been selected as the first LOP pointing of the PLATO mission~\citep{Nascimbeni2022, Nascimbeni2025, Nascimbeni2026}. Each target star observed during this phase will be monitored for at least two consecutive years. The PIC provides the stellar reference sample for target selection, mission planning, and performance assessment. It is based primarily on \textit{Gaia} Data Release 3~\citep[DR3;][]{Vallenari2023} and combines astrometric and photometric information with three-dimensional reddening maps of the local interstellar medium~\citep{Lallement2022}. The targets are organized into several samples defined according to PLATO science requirements. For our yield simulations, we used the core science target list, the PLATO Input Catalog of targets (tPIC), which includes:
\begin{itemize}
    \item P1 and P2: F5--K7 main-sequence stars satisfying strict noise requirements ($<50$ parts per million (ppm) in 1\,h photometry), with P2 selecting the brightest targets ($V \leq 8.5$\,mag) and P1 extending down to $V \leq 11$\,mag;
    \item P5: F5--late-K dwarfs down to $V \leq 13$\,mag, providing a broader statistical sample;
    \item P4: M dwarfs down to $V \leq 16$\,mag.
\end{itemize}

We classified spectral types using effective-temperature ($T_\mathrm{eff}$) boundaries from the updated sequence of~\citet{Pecaut2013}\footnote{\url{https://www.pas.rochester.edu/~emamajek/EEM_dwarf_UBVIJHK_colors_Teff.txt}}. We then applied a set of quality and astrophysical filters to the raw LOPS2 tPIC catalog. We retained only targets with the highest available \textit{Gaia} DR3 data-quality flag. We then removed known eclipsing and spectroscopic binary stars, as they could mimic planetary transits or affect detectability estimates. We also excluded stars with zero camera coverage, \texttt{BOLnCameraObsNCAM\_T = 0}, because these objects fall within CCD gaps or slightly outside the nominal field of view. Finally, we retained only stars classified as F-, G-, K-, or M-type targets using \textit{Gaia} DR3 photometry combined with extinction maps, corresponding to PIC \texttt{caseFlag} 1 and 2.

To ensure consistency with the 5\,Gyr synthetic planetary populations, we estimated the surface gravity of each star from its catalog mass and radius as $\log g = \log(M) - 2\log(R) + 4.437$~\citep{Smalley2005} and applied two astrophysical cuts. First, we excluded subgiants, adopting $\log g \ge 4$ as the dwarf-star criterion~\citep{Rodrigo2024}. This choice restricts the sample to main-sequence stars, for which the adopted NGPPS populations provide a more consistent description. Second, we excluded stars with $M \ge 1.26\,M_\odot$. This upper limit is set by the available NGPPS stellar-mass grid and by the 5\,Gyr evolutionary snapshot, since stars above this mass can have main-sequence lifetimes shorter than 5\,Gyr.

After filtering, we grouped the stars by spectral type, apparent magnitude, and stellar mass. The magnitude bins are centered at $V = 8$ to $V = 16$\,mag in steps of 1\,mag, covering the range $7.5 \leq V \leq 16.5$\,mag. Stellar masses were assigned to four intervals: $[0.1,0.4)$, $[0.4,0.6)$, $[0.6,0.85)$, and $[0.85,1.26)\,M_\odot$. These boundaries were chosen using a geometric nearest-neighbor criterion relative to the central stellar masses of the NGM14, NGM11, NGM12, and NG75 synthetic populations, namely $0.3$, $0.5$, $0.7$, and $1.0\,M_\odot$, respectively. Empirical checks on the mean stellar mass within each bin showed good agreement for the low- and intermediate-mass ranges. The highest-mass bin, $[0.85,1.26)\,M_\odot$, has a mean mass of about $1.10\,M_\odot$ because of the contribution of F-type and early-G-type stars. In the absence of NGPPS populations tailored to higher-mass stars, we associated this bin with the $1.0\,M_\odot$ population. Of the $25\,513$ F-type stars in our final sample, $25\,485$ (99.9\%) have masses above $1\,M_\odot$, as do $25\,701$ of the $38\,020$ G-type stars (67.6\%). Together, these stars represent 63.9\% of the full sample. However, since spectral types were defined from $T_{\mathrm{eff}}$, while NGPPS populations were assigned independently according to stellar mass, some spectral-type--mass-bin combinations may appear non-standard, particularly near the classification boundaries.

Overall, the successive selection steps reduce the initial stellar sample to about 140\,000 after the catalog-quality and binary filters, and to roughly 105\,000 after the surface-gravity selection. The remaining stellar-mass and spectral-type constraints yield the final working sample of 80\,157 dwarf stars. Each star in the final sample was then assigned to the closest available synthetic planetary population in stellar mass.

\section{Analysis}

The goal of our computational pipeline was to translate the intrinsic planetary populations predicted by formation models into a predicted number of PLATO detections under different observing assumptions. The initial stellar sorting produced 144 subsamples, defined by four spectral types (F, G, K, and M), nine magnitude bins (centered at $V = 8$ to $V = 16$\,mag), and four stellar-mass intervals. The detailed breakdown is reported in Table~\ref{tab:pic_sorting} in Appendix~A. Each catalog star was associated with the synthetic planetary population corresponding to its stellar-mass bin. We then restricted the synthetic planets to radii between $0.5$ and $16\,R_\oplus$ and orbital periods between $0.5$ and $10\,000$\,d, defining the parameter space adopted for the occurrence-rate calculation (see Fig.~\ref{fig:ng75} in Appendix~A). The upper period limit was chosen to retain a large fraction of the synthetic planetary population, independently of observational constraints.

To account for the main observational biases and convert the synthetic populations into an expected detectable yield, we evaluated detectability on a planet-by-planet basis. For each synthetic planet, we computed the expected $\mathrm{S/N}$ and the number of observed transits. This calculation combined the orbital and physical parameters of the synthetic planet with the radius and photometric noise of the paired catalog star. We considered photometric detectability only. A full treatment of residual false-positive contamination, including unresolved BEBs and stellar activity-induced false alarms~\citep{Canocchi2023, Bray2025}, is beyond the scope of this work.

For each catalog star, we selected the synthetic planets that satisfied our detectability criteria and summed their individual geometric transit probabilities. This produced an expected yield matrix for that star. We then summed these matrices over all stars within a given subsample to obtain the expected yield for each stellar group. This procedure was repeated for all 144 subsamples. 
Finally, we combined the subsample matrices to compute the total expected exoplanet yield, grouped the planets by physical radius following~\citet{Fressin2013} and~\citet{Matuszewski2023} as listed in Table~\ref{tab:planetradius} (where each radius interval includes its lower bound and excludes its upper bound, except for Jupiters, for which both bounds are included), and applied the same framework to identify small planets in the HZ. We defined small planets as those with $0.5 \leq R_p < 2\,R_\oplus$, encompassing the sub-Earth, Earth-sized, and super-Earth radius classes. This upper radius limit is consistent with the size criterion adopted for terrestrial planets in PLATO's science requirements~\citep{RedBook2025}. Because the super-Earth interval ($1.25 \leq R_p < 2\,R_\oplus$) spans the radius valley near $1.8\,R_\oplus$, this classification is based exclusively on planetary radius and does not imply a rocky composition. The selected sample may therefore include volatile-rich planets or planets retaining residual gaseous envelopes. Accordingly, the expected HZ yield should not be interpreted as the number of potentially habitable planets.

The uncertainties reported throughout this work represent formal statistical counting errors only. In each radius--period bin, we estimated them assuming Poisson statistics and expressed them as $\sqrt{N}$, where $N$ is the expected number of detectable planets. These uncertainties therefore do not include systematic effects associated with the adopted formation models, stellar catalog properties, instrumental-noise prescription, or residual false-positive contamination.

We repeated the full calculation for each PLATO observing strategy considered in this work: 2+2-year, 3+1-year, and a continuous 4-year pointing. This step is necessary because the time baseline affects the number of observed transits and therefore the detectability of long-period planets. The following subsections describe the analytical factors and corrections included in the calculation.

\begin{table}
    \renewcommand{\arraystretch}{1.3} 
    \centering
    \caption{Planet classification by radius.}
    \label{tab:planetradius}
    \begin{tabular}{cl}      
        \hline\hline               
        Planet radius ($R_\oplus$) & Planet type \\
        \hline                      
        16.00--6.00 & Jupiters     \\
        6.00--2.00  & Neptunes     \\
        2.00--1.25  & Super-Earths \\
        1.25--0.75  & Earths       \\
        0.75--0.50  & Sub-Earths   \\
        \hline                                  
    \end{tabular}
\end{table}

\subsection{Occurrence rate}

In exoplanet demographics, the occurrence rate quantifies how many planets are expected per star within a given region of parameter space, usually defined by bins in planetary radius and orbital period. We defined it as
\begin{equation}
\eta = \frac{N_p}{N_\star},
\label{eq:occ_rate}
\end{equation}
where $N_p$ is the number of planets in a given logarithmic bin of planetary radius and orbital period, and $N_\star$ is the number of host stars considered. This quantity therefore represents the mean number of planets per star in that bin. When applied to our synthetic populations, this definition provides the model occurrence rate before applying observational selection effects. In this case, $N_p$ is the number of simulated planets in a given radius--period bin, and $N_\star$ is the number of simulated planetary systems, fixed to 1000 for each Bern population. As an illustrative example, the left panel of Fig.~\ref{fig:ng75matrices} in Appendix~A shows the occurrence-rate matrix of the NG75 population, which is the synthetic population most frequently assigned to our stellar sample.

\subsection{Detection constraints and expected yield}

To convert the intrinsic occurrence rate into an expected detectable yield, we evaluated the $\mathrm{S/N}$ of each synthetic transit signal. The $\mathrm{S/N}$ quantifies whether a transit signal can be distinguished from the combined photometric noise on the adopted timescale. We adapted the standard formulation used for \textit{Kepler} data~\citep{Biazzo2022} by replacing the mission-specific noise terms with PLATO parameters and adopting the appropriate reference timescale:
\begin{equation}
\mathrm{S/N} = \frac{\delta}{\mathrm{NSR}_{\mathrm{tot}}} \sqrt{t_{\mathrm{tr}}\, n_{\mathrm{tr}}} \, .
\label{eq:snr}
\end{equation}
Here, the transit signal is represented by the depth $\delta$, which we approximated as $\delta \approx (R_p/R_\star)^2$, neglecting limb darkening. The remaining terms describe the temporal sampling of the signal: $t_{\mathrm{tr}}$ is the transit duration in hours and $n_{\mathrm{tr}}$ is the number of observed transits. Following the analytical framework of~\citet{Matuszewski2023}, we adopted the circular, central-transit approximation $t_{\mathrm{tr}} = P_{\mathrm{orb}}R_\star/(\pi a)$, where $P_{\mathrm{orb}}$ is the orbital period and $a$ is the semi-major axis.

The theoretical number of transits within the observational window, $T_{\mathrm{obs}}$, was first estimated as $T_{\mathrm{obs}}/P_{\mathrm{orb}}$. We then imposed a minimum requirement of two observed transits, $n_{\mathrm{tr}} \ge 2$. This simple ratio alone can misclassify long-period planets because the number of observed transits depends on the orbital phase at the start of the observations. To account for this effect, we introduced a random initial transit epoch, $t_0$, uniformly sampled between $0$ and $P_{\mathrm{orb}}$, and counted a transit only if it was fully contained within the observing window. For the $k$-th transit, this condition is written as
\begin{equation}
t_0 + k P_{\mathrm{orb}} + t_{\mathrm{tr}} \le T_{\mathrm{obs}}, \qquad k = 0, 1, 2, \dots.
\label{eq:firsttransit}
\end{equation}
Counting all transits that satisfy Eq.~(\ref{eq:firsttransit}) gives the effective number of observed transits, $n_{\mathrm{tr}}$, which increases by one when the orbital phase allows an additional complete transit within the observing window, beyond those guaranteed. In particular, requiring this condition to hold at least for $k = 1$ allows long-period systems with a fractional expected number of transits between one and two to satisfy the two-transit requirement when their initial orbital phase is favorable.

The denominator of Eq.~(\ref{eq:snr}) accounts for instrumental and stellar noise through the total noise-to-signal ratio, $\mathrm{NSR}_{\mathrm{tot}}$. This quantity is conventionally evaluated over 1\,h and is the reference metric for PLATO photometric precision. As introduced by~\citet{Borner2024}, it includes photon noise from the target star, random noise from independent sources, and systematic noise, added in quadrature. We retrieved $\mathrm{NSR}_{\mathrm{tot}}$ directly from the PIC, using the \texttt{BOLrandomSysNSRNCAM\_T} column. This parameter provides the typical beginning-of-life total noise and accounts for the number of Normal Cameras observing each target. These typical values include updated instrumental estimates and provide a more realistic representation of the expected in-flight performance than strictly conservative mission requirements.

A planet was considered photometrically detectable when its $\mathrm{S/N}$ met or exceeded a chosen threshold. Space-based transit searches commonly adopt thresholds in the range $\mathrm{S/N}\sim7.1$--10~\citep{RedBook2025}. We adopted $\mathrm{S/N} \ge 6$ as our fiducial threshold to obtain an inclusive estimate of the photometrically accessible sample, especially for small planets. This choice should be interpreted as an upper-limit scenario for candidate recovery. We also considered a more conservative case with $\mathrm{S/N} \ge 10$, as discussed in Sect.~5.3.

A planet satisfying the photometric criteria must also have the correct orbital geometry to transit. For a planet on a circular orbit, the geometric transit probability can be approximated as $p_{\mathrm{tra}} \approx R_\star/a$~\citep{Borucki1984}. This expression neglects the planetary radius and eccentricity. The circular-orbit assumption is consistent with previous yield studies, but it remains an approximation because eccentricity distributions can differ between single- and multi-planet systems~\citep{Xie2016}. For a statistical yield estimate, we therefore adopted the circular-orbit expression as a first-order geometric correction, while noting that eccentricity effects are not explicitly modeled.

By defining $N'_p$ as the subset of synthetic planets that pass the $\mathrm{S/N}$ threshold and the two-transit requirement, we identified the planets that are photometrically accessible if they transit. The expected detectable yield per star, $y_{\mathrm{exp}}$, was then computed by summing the individual geometric transit probabilities of these planets and dividing by the total number of simulated host stars, $N_{\star}$:
\begin{equation}
y_{\mathrm{exp}} = \frac{1}{N_{\star}} \sum_{n=1}^{N'_p} \frac{R_{\star}}{a_n} .
\label{eq:expected_yield}
\end{equation}
Here, $N_{\star}=1000$ for each Bern population. The right panel of Fig.~\ref{fig:ng75matrices} in Appendix~A shows an example expected-yield matrix for the NG75 population, computed for a reference solar-like target with $M_\star=1.0\,M_\odot$, $R_\star=1.0\,R_\odot$, $V = 11$\,mag, $\mathrm{NSR}_{\mathrm{tot}} \approx 45$\,ppm in 1\,h~\citep{Borner2024}, and a 2-year continuous observing window. This matrix illustrates the calculation performed for each catalog star before summing the expected yield over the full stellar sample.

\subsection{Completeness and survey limits}

To assess the detectability limits in our framework, we separated the intrinsic planet distribution from the observational selection effects introduced by photometric sensitivity, time sampling, and transit geometry. We defined the detection completeness, $\mathcal{C}_{\mathrm{det}}$, as the ratio between the expected yield in Eq.~(\ref{eq:expected_yield}) and the intrinsic occurrence rate of the synthetic population in Eq.~(\ref{eq:occ_rate}). For a given orbital-period and planet-radius bin, this is
\begin{equation}
\mathcal{C}_{\mathrm{det}}(P,R) = \frac{y_{\mathrm{exp}}(P,R)}{\eta(P,R)} .
\label{eq:completeness}
\end{equation}
This dimensionless quantity measures the expected fraction of the intrinsic synthetic population that remains accessible after applying the geometric and photometric selection effects included in our calculation.

\begin{figure}
   \centering
   \includegraphics[width=\hsize]{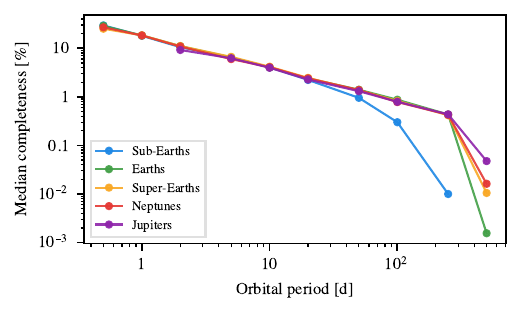}
   \caption{Median positive completeness for the NG75 population in the 2-year reference case, computed for a reference solar-like target with $M_\star=1.0\,M_{\odot}$, $R_\star=1.0\,R_{\odot}$, $V = 11$\,mag, $\mathrm{NSR}_{\mathrm{tot}} \approx 45$\,ppm in 1\,h. Completeness is highest for close-in planets and decreases toward longer periods because of the decreasing geometric transit probability and the two-transit requirement. Sub-Earths lose sensitivity at shorter periods than larger planets because of their shallower transit depths. Masked values at short periods reflect regions not populated by the synthetic model, rather than instrumental limits.}
   \label{fig:ng75completeness}
\end{figure}

Bins with $\eta(P,R)=0$ are mathematically undefined in Eq.~(\ref{eq:completeness}). In the implementation, these bins were assigned a null placeholder value. In constructing the logarithmic visualization, all non-positive values were masked. Therefore, the class-dependent curves in Fig.~\ref{fig:ng75completeness} should be interpreted as a diagnostic visualization of the median positive completeness in the populated regions of the synthetic parameter space. They are not used to compute the final yield, which is obtained directly from Eq.~(\ref{eq:expected_yield}).

We applied this metric to the representative case shown in Fig.~\ref{fig:ng75completeness}, where completeness is expressed as a percentage. The purpose of this diagnostic plot is to illustrate where the adopted survey model retains nonzero sensitivity and how this sensitivity depends on planet size and orbital period. For each planet class, we computed the median positive completeness over the corresponding radius bins defined in Table~\ref{tab:planetradius}. The highest completeness occurs for close-in planets, for which the geometric transit probability is larger and repeated transits allow the signal to reach the adopted $\mathrm{S/N}$ threshold more easily.

Outside this favorable region, two main effects reduce completeness. First, the geometric transit probability decreases toward longer orbital periods. Second, the requirement of at least two observed transits within a 2-year observing window introduces a rapid loss of sensitivity at periods of several hundred days, where the probability of observing two complete transits becomes small. The completeness decreases more rapidly for sub-Earths than for larger planets. Their shallower transit depths require more observed transits to reach $\mathrm{S/N} \ge 6$, causing them to fall below the photometric detection limit at shorter orbital periods than Earth-sized planets and super-Earths.

Masked values at very short periods do not necessarily indicate instrumental limitations. For example, the absence of short-period Jupiters reflects regions of parameter space where the Bern models do not produce planets. In these bins, $\eta(P,R)=0$, so the completeness is undefined and is not interpreted as zero detection efficiency. 
Hot Jupiters are nevertheless observed at very short orbital periods, potentially as a result of orbital migration~\citep{Dawson2018}. Their large radii and high transit probabilities also favor their detection in transit surveys. Therefore, their absence from the synthetic population does not imply that PLATO would be unable to detect them.

This representative case illustrates how the combination of transit geometry, photometric sensitivity, and the two-transit requirement limits the expected detections of longer-period planets during a standard 2-year LOP. This loss of sensitivity motivates the comparison of the full nominal mission under the 2+2-year, 3+1-year, and 4-year observing strategies.

\begin{table*}
    \renewcommand{\arraystretch}{1.3}
    \centering
    \caption{Total expected number of PLATO detections by planet-radius class for the three observing strategies.}
    \label{tab:total_yield_by_planet_type}
    \begin{tabular}{l c c c c c}
    \hline\hline
    Observing strategy & Jupiters & Neptunes & Super-Earths & Earths & Sub-Earths \\
    \hline
    2+2-year & $1073 \pm 33$ & $9894 \pm 99$ & $9499 \pm 97$ & $10\,360 \pm 100$ & $3048 \pm 55$ \\
    3+1-year & $2546 \pm 50$ & $28\,500 \pm 170$ & $25\,070 \pm 160$ & $13\,520 \pm 120$ & $2787 \pm 53$ \\
    4-year   & $556 \pm 24$ & $5152 \pm 72$ & $4855 \pm 70$ & $6156 \pm 78$ & $2367 \pm 49$ \\
    \hline
    \end{tabular}
\end{table*}

\subsection{The habitable zone}

A further step in our analysis was to estimate the expected number of small planets ($R_p < 2\,R_\oplus$) located in the HZ. We defined the HZ as the range of orbital distances where a planet could maintain surface liquid water, provided that suitable atmospheric conditions are present. We computed the inner and outer HZ boundaries, expressed in astronomical units, following the empirical formulation of~\citet{Kopparapu2013}:
\begin{equation} 
d_{\mathrm{HZ}} = \sqrt{\frac{L_{\star}/L_{\odot}}{S_{\mathrm{eff}}}} ,
\end{equation} 
where $L_{\star}/L_{\odot}$ is the stellar luminosity in solar units and $S_{\mathrm{eff}}$ is the effective stellar flux at the HZ boundary. The latter is parameterized as
\begin{equation} 
S_{\mathrm{eff}} = S_{\mathrm{eff}\odot} + aT_{\star} + bT_{\star}^{2} + cT_{\star}^{3} + dT_{\star}^{4} ,
\end{equation}
with $T_{\star} = T_{\mathrm{eff}} - 5780\,\mathrm{K}$. The coefficients $S_{\mathrm{eff}\odot}$, $a$, $b$, $c$, and $d$ depend on the adopted HZ limit. In this work, we adopted the conservative HZ, bounded by the Runaway Greenhouse and Maximum Greenhouse limits on the inner and outer edges, respectively. Unless explicitly stated otherwise, all subsequent references to the HZ refer to this conservative definition.

For each target, we computed $L_{\star}$ from the catalog stellar radius and effective temperature using the Stefan--Boltzmann law. We then evaluated the corresponding HZ boundaries star by star. The Kopparapu et al. prescription is valid for $2600\,\mathrm{K} \leq T_{\mathrm{eff}} \leq 7200\,\mathrm{K}$, which covers the sample of F-, G-, K-, and M-type stars considered here.

This star-by-star calculation allowed us to identify which expected detections fall within the HZ of their host stars, rather than adopting fixed period ranges or representative stellar parameters. Combined with the detectability framework described above, this approach provides a consistent estimate of the expected yield of small HZ planets. These radiative HZ limits should not be interpreted as a direct assessment of habitability. They do not include effects related to atmospheric composition beyond the adopted climate models, stellar magnetic activity, flaring, or long-term atmospheric escape. These processes must therefore be considered separately when interpreting the physical conditions of individual candidates.

\section{Results}

In this section, we present the expected PLATO exoplanet yield obtained by combining the LOPS2 stellar target sample with the mass-dependent NGPPS synthetic planetary populations. We evaluated three observing strategies: 2+2-year, 3+1-year, and a continuous 4-year pointing. Since our stellar catalog is based on the southern LOPS2 field, the multi-pointing scenarios were constructed by scaling the corresponding single-field simulations. For the 2+2-year strategy, we multiplied the 2-year yield by a factor of two, assuming that the northern LOP field will have a stellar distribution statistically comparable to that of the southern field. For the 3+1-year strategy, we combined the yield from a single 3-year LOP with six times the yield from a 2-month SOP, using the same field as a representative proxy for the additional pointings. All predictions below assume a detection threshold of $\mathrm{S/N} \ge 6$ and require at least two observed transits.

\subsection{Total expected exoplanet yield}

\begin{figure*}
   \centering
   \includegraphics[width=1\textwidth]{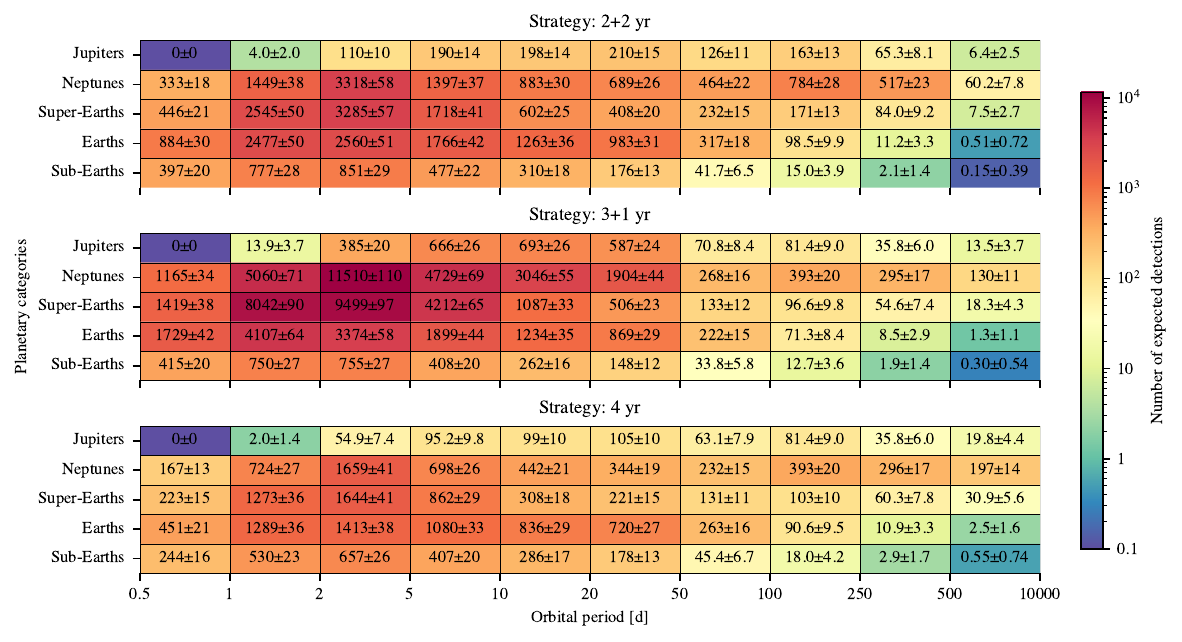}
   \caption{Expected PLATO detections across the radius--period parameter space for the 2+2, 3+1, and continuous 4-year observing strategies.}
   \label{fig:totalyield}
\end{figure*}

Table~\ref{tab:total_yield_by_planet_type} summarizes the total number of expected detections and their formal Poisson counting uncertainties for the three observing strategies, broken down by planet-radius class. The largest predicted yield is obtained for the 3+1-year strategy, with $72\,420 \pm 270$ expected detections. The 2+2-year strategy yields $33\,870 \pm 180$ expected detections, while the continuous 4-year pointing yields $19\,090 \pm 140$. All expected yields and their Poisson uncertainties are computed from the unrounded values, with uncertainties reported to two significant figures and central values rounded to the matching precision; consequently, summing the rounded entries across a table row can differ slightly from the rounded strategy total. Figure~\ref{fig:totalyield} shows how these expected detections are distributed in the planet-radius--orbital-period parameter space.

For all observing strategies, the expected yield is strongly concentrated at short orbital periods, predominantly at $P \leq 50$\,d. Neptunes, super-Earths, and Earth-sized planets account for most of the expected detections. The concentration toward short periods is primarily driven by the observational selection effects included in Eqs.~(\ref{eq:snr}) and~(\ref{eq:expected_yield}). The geometric transit probability decreases with increasing semi-major axis, favoring close-in planets, while shorter orbital periods allow a larger number of transits, $n_{\mathrm{tr}}$, to be observed within a fixed observing window, thereby increasing the total $\mathrm{S/N}$. At fixed stellar and observational properties, larger planets remain detectable over a wider range of orbital periods because their deeper transit signals produce a higher $\mathrm{S/N}$, whereas the detectability of smaller planets decreases at progressively shorter periods.

The ranking among the observing strategies mainly reflects the effective number of stellar targets included in each scenario. In our scaling, the 3+1-year strategy combines one 3-year LOP with six 2-month SOPs and therefore produces the largest total yield. The 2+2-year strategy follows because it combines the yields from two independent 2-year fields. The continuous 4-year pointing gives the lowest total yield because it is restricted to a single field. Nevertheless, its longer uninterrupted baseline improves the sensitivity to long-period planets within that field. Although the 2+2-year strategy still gives the largest absolute yield in the $250 < P \leq 500$\,d bin because it covers two fields, the continuous 4-year strategy produces the largest yield in the longest-period bin, $500 < P \leq 10\,000$\,d, where its longer baseline increases the probability of observing at least two transits.

\begin{figure*}[htbp]
   \centering
   \includegraphics[width=0.9\textwidth]{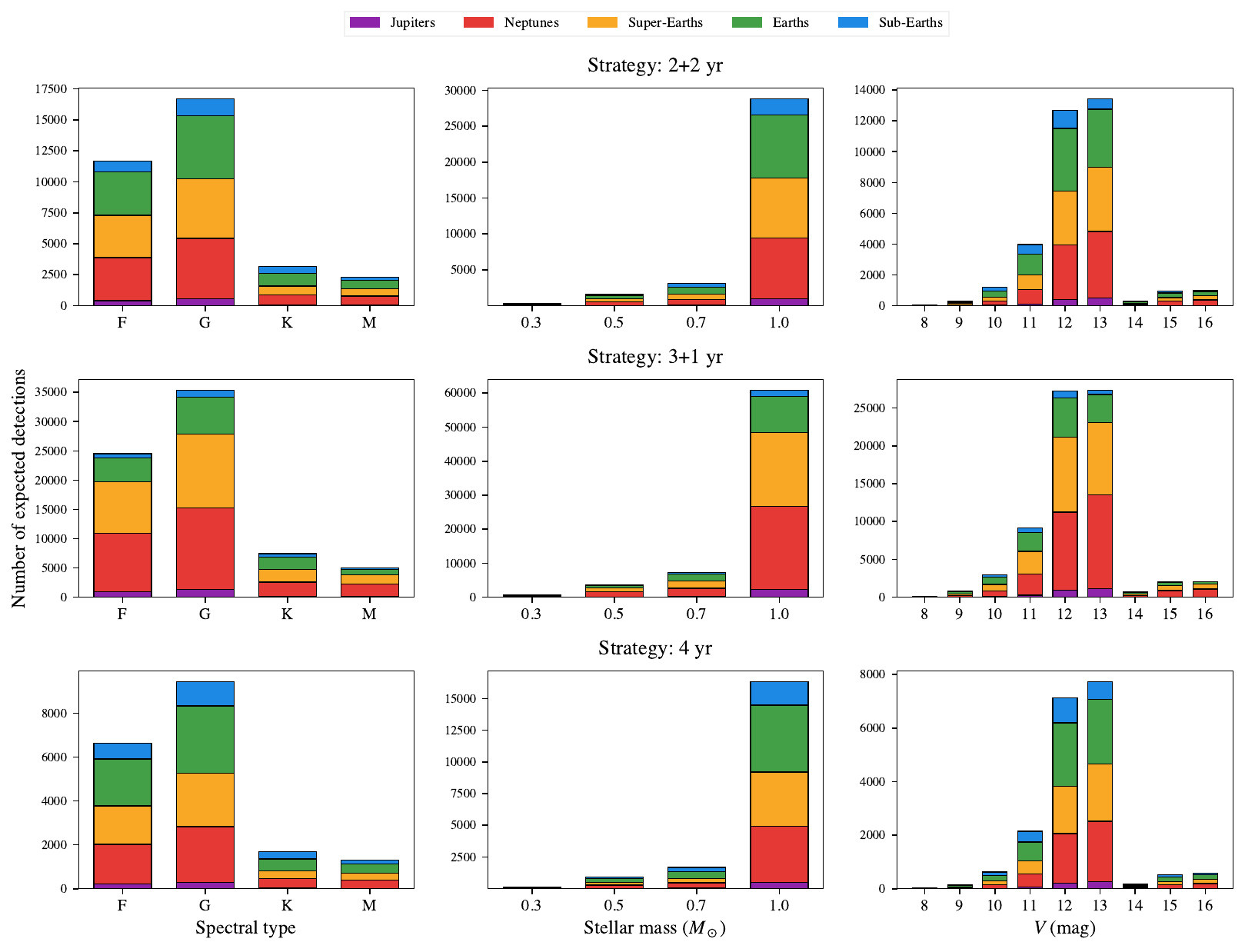}
   \caption{Expected-yield distributions for the 2+2-year (top), 3+1-year (middle), and continuous 4-year (bottom) observing strategies. Expected detections are grouped by host-star spectral type (left), assigned stellar-mass bin (middle), and apparent $V$ magnitude (right), and are subdivided by planet-radius class. The vertical scale differs among panels.}
   \label{fig:compareyield}
\end{figure*}

Figure~\ref{fig:compareyield} breaks down the total expected yield by host-star spectral type, stellar-mass bin, and apparent $V$ magnitude for the three observing strategies. 
Although the three strategies produce different total numbers of expected detections, the main demographic and observational trends remain broadly similar across the three cases.

The left panels show the distribution by spectral type. F- and G-type stars dominate the expected yield in absolute terms because of their abundance in the selected PLATO target sample and their favorable photometric precision. M dwarfs produce fewer expected detections overall, but Earth-sized planets and sub-Earths account for a larger fraction of their yield. Their smaller stellar radii produce deeper transits for a given planetary radius, partly compensating for their generally fainter apparent magnitudes.

The middle panels show the distribution by stellar-mass bin. Most expected detections fall within the highest mass bin, $[0.85,1.26)\,M_\odot$, which is coupled to the $1.0\,M_\odot$ synthetic population. This peak does not imply a higher intrinsic planet occurrence around these stars. Instead, it mainly reflects the number of F-type and early-G-type targets in the selected catalog that satisfy the PLATO noise requirements, together with the use of the closest available NGPPS population for this mass range.

The right panels show the distribution by apparent magnitude. For most planet classes, the total expected yield peaks at $V = 12$--$13$\,mag, reflecting both the magnitude distribution of the input sample and the decline in photometric precision toward fainter targets. At $V > 13$\,mag, detections require sufficiently strong signals or a favorable number of observed transits. The faint end of the sample, $V \geq 14$\,mag, is therefore dominated by expected detections of small planets around low-mass stars, whose detectability partly offsets the higher photometric noise. These systems contribute substantially to the small-planet yield, although their faint magnitudes may make ground-based radial-velocity follow-up more challenging.

\subsection{Small planets in the habitable zone}

A key goal of PLATO is to detect and characterize terrestrial planets in the HZs of bright stars. Using the conservative HZ boundaries computed star by star from the \citet{Kopparapu2013} prescription, we selected the expected detections with $0.5 \leq R_p < 2\,R_\oplus$. Consistent with the radius-based definition introduced in Sect.~3, this sample comprises the sub-Earth, Earth-sized, and super-Earth radius classes without implying a specific planetary composition. The resulting yields should therefore be regarded as inclusive estimates.

Table~\ref{tab:rocky_hz} summarizes the expected yields and their formal Poisson uncertainties. The 2+2-year strategy gives the highest nominal estimate, with 54.0 super-Earths, 37.5 Earth-sized planets, and 10.9 sub-Earths, corresponding to a total of $102 \pm 10$ expected detections. The 3+1-year strategy gives $85.2 \pm 9.2$ expected detections, including 44.9 super-Earths, 30.8 Earth-sized planets, and 9.5 sub-Earths. The continuous 4-year pointing gives a comparable total of $84.8 \pm 9.2$, comprising 46.5 super-Earths, 28.2 Earth-sized planets, and 10.1 sub-Earths.

This ranking differs from that found for the total exoplanet yield. The 3+1-year strategy maximizes the overall yield because it samples the largest effective number of targets and is dominated by short-period planets. Small planets in the HZ generally have longer orbital periods, particularly around F-, G-, and K-type stars. The 2-month SOPs therefore contribute only weakly to this yield because they satisfy the two-transit requirement only for the shortest HZ periods. The 2+2-year strategy instead combines two independent fields observed for two years each. The continuous 4-year pointing covers only one field, but its uninterrupted baseline improves the sensitivity to longer-period HZ planets within that field.

\begin{figure}
   \centering
   \includegraphics[width=\hsize]{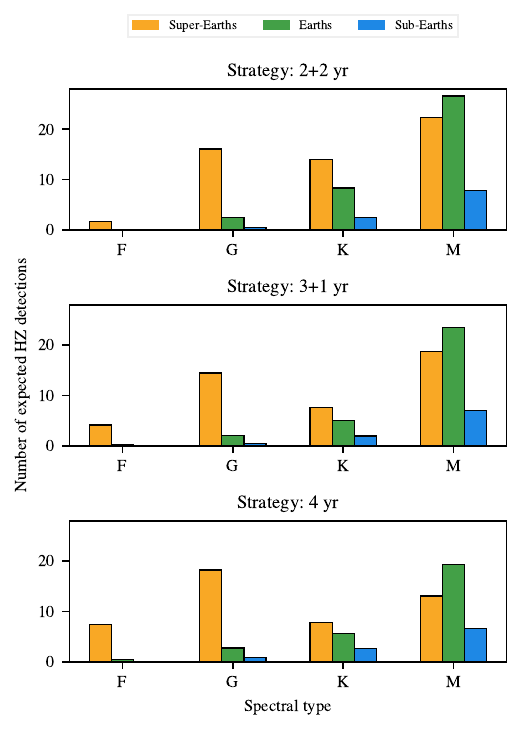}
    \caption{Expected detections of small planets in the HZ as a function of host-star spectral type for the three observing strategies.}
   \label{fig:hzbyclass}
\end{figure}

Figure~\ref{fig:hzbyclass} shows the distribution of the expected detections of small HZ planets by host-star spectral type. Earth-sized planets and sub-Earths are strongly concentrated around M dwarfs in all three strategies. Around these stars, the HZ occurs at shorter orbital distances than around earlier-type stars, increasing both the geometric transit probability and the number of observable transits. Their smaller stellar radii also improve the photometric detectability of small planets.

Super-Earths show a broader distribution across spectral types. In the 2+2-year and 3+1-year strategies, the largest contributions come from G- and M-type dwarfs, with a non-negligible contribution from K dwarfs. In the continuous 4-year pointing, earlier-type stars become more prominent, particularly for super-Earths around F- and G-type stars, whose HZs correspond to longer orbital periods. The HZ yield therefore reflects the combined effects of stellar demographics, transit depth, HZ orbital period, observing baseline, and the two-transit requirement. To investigate a subset more closely resembling Earth--Sun systems, we further restricted the sample to G-type hosts and planets with $0.75 \leq R_p < 2\,R_\oplus$, although these candidates should not necessarily be regarded as true Earth analogs.

The distribution with host-star apparent magnitude is shown in Fig.~\ref{fig:hzyieldbymag} in Appendix~A. Super-Earth HZ detections peak at $V = 12$--$13$\,mag, where the combination of target abundance and photometric precision is most favorable. This population is therefore concentrated at magnitudes that are comparatively accessible for follow-up observations.

Earth-sized HZ detections extend toward fainter magnitudes, with a strong contribution at $V \geq 14$\,mag and a peak near $V = 15$\,mag, consistent with the dominant contribution of M dwarfs. Their faint optical magnitudes may, however, make precise ground-based radial-velocity follow-up challenging, particularly with optical high-resolution spectrographs. At infrared wavelengths, M dwarfs are comparatively brighter, making some of these systems potentially favorable targets for atmospheric characterization with the James Webb Space Telescope and the Atmospheric Remote-sensing Infrared Exoplanet Large-survey mission. Sub-Earth HZ detections show a similar qualitative distribution, although their lower absolute numbers make the trend less statistically pronounced. 

Finally, Fig.~\ref{fig:hz_relfreq} in Appendix~A shows the expected HZ yield normalized by the number of observed targets in each bin. This per-target diagnostic distinguishes stellar regimes that are favorable for small HZ planet detection from those that dominate the absolute yield primarily because they contain more targets. Within the adopted framework, the maps identify the low-mass M-dwarf bins as particularly favorable for detecting small planets in the HZ. Further details are provided in Appendix~A.

\section{Discussion}

The results presented in Sect.~4 provide an updated estimate of the expected PLATO exoplanet yield based on the optimized LOPS2 field and the adopted detectability framework. In this section, we place these results in the broader context of exoplanet demographics, discuss their observational implications, and assess the main limitations of our analysis.

\begin{table}
    \renewcommand{\arraystretch}{1.3}
    \setlength{\tabcolsep}{4.8pt}
    \centering
    \caption{Expected detections of radius-selected small planets in the conservative HZ, categorized by planet-radius class and observing strategy.} 
    \label{tab:rocky_hz}
    \begin{tabular}{l c c c}      
    \hline\hline               
    Observing strategy & Super-Earths & Earths & Sub-Earths \\         
    \hline                      
    2+2-year & $54.0 \pm 7.4$ & $37.5 \pm 6.1$ & $10.9 \pm 3.3$ \\
    3+1-year & $44.9 \pm 6.7$ & $30.8 \pm 5.5$ & $9.5 \pm 3.1$ \\
    4-year   & $46.5 \pm 6.8$ & $28.2 \pm 5.3$ & $10.1 \pm 3.2$ \\
    \hline                                  
    \end{tabular}
\end{table}

\subsection{Relation to previous yield estimates}

PLATO yield estimates have been explored in several previous studies, using different stellar samples, occurrence prescriptions, population models, detectability criteria, and observing-strategy assumptions. These differences make the literature useful as a reference context, while limiting direct numerical comparisons. The mission overview by~\citet{RedBook2025} provides the broad observational framework, while more detailed studies have quantified expected yields using empirical occurrence rates, theoretical population-synthesis models, or hybrid approaches. Among them,~\citet{Matuszewski2023} is an important reference because it also used NGPPS theoretical populations to estimate PLATO yields. Our analysis builds on this general line of work by using the optimized LOPS2 field, the updated PIC sample including M dwarfs, mass-dependent NGPPS populations, star-by-star HZ boundaries, and the detectability framework described in Sect.~3.

In this context, our results support the picture that the preferred observing strategy depends on the metric considered. Survey footprint and time baseline affect different regions of planet parameter space: strategies that increase the number of observed fields favor the total exoplanet yield, whereas long-duration pointings are more effective for HZ planets. In our simulations, this leads the 3+1-year strategy to maximize the total expected yield, while the 2+2-year strategy gives the highest HZ yield. A qualitatively similar trade-off was recently found by~\citet{Eschen2026}, who showed that observing a larger number of targets increases the total planet yield, whereas longer continuous monitoring improves the sensitivity to small, long-period planets.

The expected number of small planets in the HZ is particularly sensitive to the adopted assumptions. As summarized by~\citet{Cabrera2026}, previous estimates for planets smaller than $2\,R_\oplus$ in the HZs of P1 and P5 stars with $V \leq 11$\,mag span a broad range. For the 2+2-year scenario, the PLATO Definition Study Report reported 6--280 detections \citep{RedBook2017}, while \citet{Heller2022} estimated 11--34, and \citet{RedBook2025} obtained 0--95. Using the updated PIC and their adopted occurrence rate and detectability prescriptions, \citet{Cabrera2026} suggested a range of 0--60 detections. For the 3+1-year scenario, the corresponding estimates are 3--140, 8--25, 0--60, and 0--35, respectively. In our broader sample, which includes F-, G-, K-, and M-type stars in magnitude bins centered up to $V = 16$\,mag, the 2+2-year strategy gives $102 \pm 10$ expected detections in the HZ, while the 3+1-year strategy gives $85.2 \pm 9.2$ detections.

These predictions highlight PLATO's complementarity with \textit{Kepler} and TESS. \textit{Kepler} provided the statistical basis for much of modern exoplanet demographics, but extrapolating empirical occurrence rates toward long-period planets remains sensitive to completeness corrections, stellar properties, and the adopted radius and HZ definitions. TESS has provided thousands of planetary candidates around nearby stars~\citep{Guerrero2021}, and simulations of its extended mission predict more than 12\,000 total detections~\citep{Kunimoto2022}. However, TESS has limited multi-transit sensitivity to temperate planets with periods above about 250--400\,d, while leaving an important legacy of long-period single-transit candidates. \citet{Magliano2024} cross-matched TESS mono-transit candidates with the PIC, identifying 48 mono-transit events, of which at least four are expected to be observed in LOPS2. PLATO can therefore help discover new long-period planets and refine the orbital periods and planetary nature of selected TESS candidates, extending transit demographics. 

\subsection{Strategic implications for the PLATO mission}

The comparison of the three observing strategies highlights a trade-off between maximizing the total number of expected detections, sampling small planets in the HZ, and providing the temporal coverage required for planets on approximately Earth-like orbits. In our simulations, the 3+1-year strategy gives the largest total exoplanet yield, with $72\,420 \pm 270$ expected detections. This result is driven by its larger effective survey footprint, since the strategy combines one 3-year LOP with six 2-month SOPs. As shown in Sect.~4.1, the additional fields primarily increase the expected detections of short-period planets, which dominate the total yield.

The 2+2-year strategy gives the highest central estimate for the total small-planet HZ yield, with $102 \pm 10$ expected detections, compared with $85.2 \pm 9.2$ for the 3+1-year strategy and $84.8 \pm 9.2$ for the continuous 4-year pointing. However, the formal Poisson uncertainties of these estimates overlap, preventing a clear identification of a preferred strategy for maximizing the HZ yield.

The main strategic advantage of the 2+2-year configuration lies in the combination of two independent long-duration pointings, each providing a 2-year observing baseline. This configuration extends the survey over
two fields while maintaining multi-year monitoring in both, whereas the shorter SOPs contribute less to the yield of small HZ planets, which generally have longer orbital periods. Observing fields in both hemispheres may also distribute the detected systems more broadly across the sky and facilitate access to different ground-based facilities for follow-up observations. In the present analysis, however, the northern field was not modeled directly, and its yield was estimated by assuming a stellar population statistically comparable to that of LOPS2.

Most Earth-sized and sub-Earth expected detections in the HZ are associated with M dwarfs, whose shorter HZ orbital periods and smaller stellar radii favor transit detection. These targets are often optically faint, particularly at $V \geq 14$\,mag, which may make precise radial-velocity mass measurements challenging. The broader sky coverage provided by the 2+2-year strategy may increase the number and geographical distribution of potential follow-up targets, although their practical accessibility will also depend on their apparent magnitudes and on the available instrumentation.

The continuous 4-year pointing gives the lowest total yield because it covers only one field, but it provides the longest uninterrupted temporal baseline. This is particularly relevant for planets on approximately 1-year orbits, for which several years of continuous monitoring increase the opportunity to observe multiple transits. When restricting the sample to G-type hosts and planets with $0.75 \leq R_p < 2\,R_\oplus$, the continuous 4-year strategy gives the largest expected yield, with $21.0 \pm 4.6$ detections, compared with $18.6 \pm 4.3$ for the 2+2-year strategy and $16.5 \pm 4.1$ for the 3+1-year strategy. 

The final observing strategy will depend on the prioritization of the mission's scientific objectives and on the instrument performance measured in orbit. Our simulations therefore identify complementary outcomes rather than a single optimal configuration: the 3+1-year scenario maximizes the total predicted yield, the 2+2-year scenario combines multi-year monitoring with broader and potentially multi-hemisphere sky coverage, and the continuous 4-year pointing provides the most extended temporal sampling within a single field and the highest central yield of terrestrial-sized HZ planets around G-type stars.

\subsection{Impact of a stricter detection threshold}

The predictions presented in Sects.~4.1 and~4.2 adopt a detection threshold of $\mathrm{S/N}\geq6$ to provide an inclusive estimate of the photometrically accessible population. To assess the sensitivity of the HZ yield to a more conservative detectability criterion, we recomputed the expected number of small planets in the HZ for $\mathrm{S/N}$ thresholds ranging from 6 to 10.

\begin{figure}
   \centering
   \includegraphics[width=\hsize]{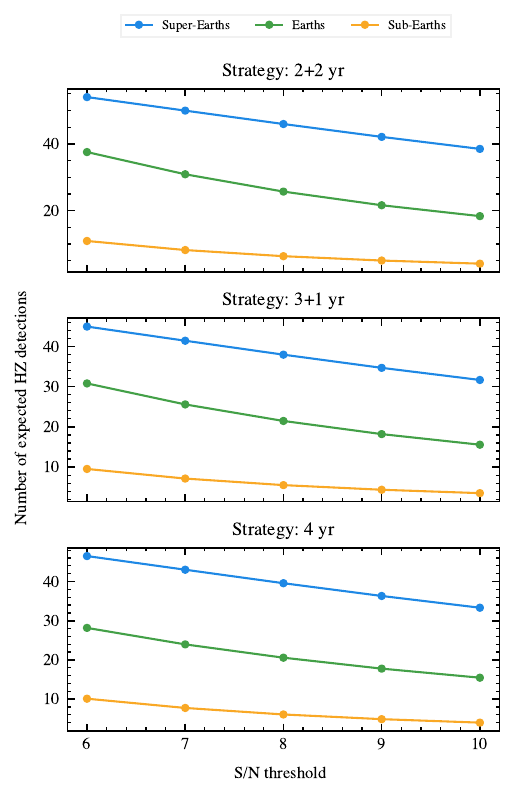}
    \caption{Expected detections of small planets in the HZ as a function of the required $\mathrm{S/N}$ threshold. The gradual decline from $\mathrm{S/N}=6$ to $\mathrm{S/N}=10$ indicates that the HZ yield is not concentrated exclusively near the fiducial detection threshold.}
   \label{fig:hzsn_comparison}
\end{figure}

As shown in Fig.~\ref{fig:hzsn_comparison}, the expected yield decreases smoothly and monotonically with increasing threshold for all three observing strategies and planet-radius classes. The absence of an abrupt
decline immediately above the fiducial threshold indicates that the predicted yield is not concentrated exclusively in signals lying just above $\mathrm{S/N}=6$.

Using $\mathrm{S/N}\ge10$ as a representative conservative case, the total number of expected detections in the HZ in the 2+2-year strategy decreases from 102 to 60.9. The effect becomes progressively stronger toward smaller planetary radii. The number of super-Earths decreases by approximately 29\%, from 54.0 to 38.5, while the number of Earth-sized planets decreases by approximately 51\%, from 37.5 to 18.3. Sub-Earths experience the largest relative reduction, decreasing from 10.9 to 4.1, or by approximately 63\%.

This behavior follows from the shallower transit depths of smaller planets. Reaching a higher $\mathrm{S/N}$ threshold requires a stronger transit signal or a larger number of observed transits. Because small planets in the HZ generally have longer orbital periods, only a limited number of transits can be observed within a 2--4-year baseline, causing the smallest planets to fall below the detection threshold first.

We also repeated the calculation for the full exoplanet population using $\mathrm{S/N}\geq10$. The total yield decreases for all observing strategies and planet-radius classes, with the largest relative losses among the smallest planets. Nevertheless, the principal demographic trends remain unchanged: the yield is still dominated by short-period Neptunes, super-Earths, and Earth-sized planets, and the 3+1-year strategy continues to give the largest total number of expected detections. We therefore focus this sensitivity analysis on the HZ population, for which the detection threshold is particularly relevant to the main scientific objectives of the mission.

Even under the stricter $\mathrm{S/N}\ge10$ criterion, the 2+2-year strategy still yields several tens of expected detections in the HZ. This indicates that PLATO should retain a substantial HZ yield even under a more conservative photometric threshold, supporting its ability to address its core science goals. 

\subsection{Methodological limitations and physical caveats}

Several methodological and physical limitations should be considered when interpreting our yield estimates. The available NGPPS populations correspond to stellar masses of $0.3$, $0.5$, $0.7$, and $1.0\,M_\odot$. Stars more massive than $1.0\,M_\odot$ are therefore associated with the $1.0\,M_\odot$ population, an approximation that mainly affects F- and G-type targets. This may influence the predicted yield because planetary occurrence depends on stellar mass~\citep{Burn2021}. Indeed, in our adopted populations, the integrated occurrence of small planets decreases with increasing stellar mass, whereas that of giant planets increases. If these trends extend beyond $1.0\,M_\odot$, adopting the solar-mass population for more massive stars could overestimate the occurrence of small planets and underestimate that of giant planets. However, the corresponding impact on the predicted detection yields remains uncertain, particularly in the HZ, since it also depends on the orbital-period distribution and detection efficiency. A further limitation of the synthetic populations concerns their initial conditions, including the number and distribution of planetary embryos. These influence the final planetary architectures, system multiplicity, and planet-mass distribution, potentially contributing to discrepancies between synthetic and observed occurrence rates, particularly at short orbital periods~\citep{Emsenhuber2021b}.

The interpretation of HZ yields also requires considering the limitations of the adopted habitability criterion. The HZ adopted here is a radiative criterion based on~\citet{Kopparapu2013} and does not imply actual habitability~\citep{Covone2021,Covone2026}. This is particularly relevant for M-dwarf planets, whose detectability is favored by short HZ periods and small stellar radii, while magnetic activity and exo-space weather may affect atmospheric retention and surface conditions~\citep{Airapetian2020, Vidotto2024}. High-energy irradiation can drive atmospheric erosion~\citep{Atri2021}, and stellar flares can produce enhanced radiation environments~\citep{Yamashiki2019}. However, the stellar environment is not uniformly detrimental: ultraviolet irradiation and flares may also contribute to prebiotic photochemistry~\citep{Rimmer2018}. Although the Bern models include loss of primary atmospheres driven by X-ray and extreme-ultraviolet radiation, they do not fully model secondary-atmosphere erosion, stellar-wind interactions, or climate evolution. Assessing the physical conditions of individual HZ candidates will therefore require spectroscopic characterization and atmospheric modeling.

The comparison between observing strategies introduces an additional approximation. The stellar sample is based on LOPS2, while the 2+2-year and 3+1-year scenarios are obtained by scaling single-field calculations. This assumes that the additional fields have stellar populations and observational properties comparable to LOPS2. Differences in stellar demographics, magnitude distributions, field coverage, or photometric precision could therefore alter the predicted yields. These effects, together with uncertainties in the synthetic populations and noise model, are not included in the formal Poisson errors.

Beyond these modeling assumptions, our nominal yields should be interpreted as estimates of the photometrically accessible population. While our fiducial threshold of $\mathrm{S/N} \geq 6$ is intentionally inclusive, our $\mathrm{S/N}$ evaluation shows that the HZ yield decreases gradually rather than collapsing at higher thresholds, reflecting a broad distribution of signal properties. Even under a more conservative criterion of $\mathrm{S/N} \geq 10$, the expected HZ yield remains substantial, indicating that our predictions are not dominated exclusively by signals near the fiducial detection threshold and providing a solid basis for comparing PLATO observing strategies and supporting the mission's final strategic planning.

This threshold-based assessment does not, however, fully account for the completeness and reliability of the resulting detection sample. Stellar variability and correlated noise can obscure genuine signals, particularly for small planets near the detection threshold, leading to an overestimation of the actual detection yield. \citet{Canocchi2023} demonstrated that appropriate stellar-activity filtering can substantially improve transit recovery, while \citet{Krenn2024} highlighted the importance of accounting for short-timescale stellar variability when detecting and characterizing Earth-like transits.

Astrophysical false positives represent a separate issue, particularly BEBs, which can mimic planetary transits and contaminate the candidate sample. \citet{Bray2023} estimated a BEB false-positive fraction of approximately 3\% for small-planet-sized signals in the earlier LOPS0 field, although this value cannot be directly applied to LOPS2. Such contamination can be mitigated through candidate-vetting techniques: \citet{Bray2025} showed that geometric consistency checks can reject approximately 30\% of simulated BEBs in their Earth-like-period sample, while \citet{GutierrezCanales2026} reported false-positive identification efficiencies of up to 92\% using secondary-aperture photometry in PLATO simulations.

These effects have different implications for our predictions: incomplete transit recovery reduces the number of genuine planets detected, whereas BEBs reduce the reliability of the candidate sample without directly changing the underlying planetary yield. Neither effect is quantified by our formal Poisson uncertainties, and literature estimates cannot be directly used to correct our yields without a dedicated end-to-end analysis.

\section{Conclusions}

We have presented an updated estimate of the expected exoplanet yield for the ESA PLATO mission, with particular emphasis on small planets in the HZ. By combining the optimized LOPS2 field and the updated PIC sample, including M dwarfs, with mass-dependent NGPPS populations, we computed the yield within a star-by-star detectability framework. The calculation includes target-specific photometric noise and stellar properties, transit geometry, the number of observed transits, and HZ boundaries evaluated for each target.

For the full planet population, the 3+1-year strategy gives the largest yield, with $72\,420 \pm 270$ expected detections, compared with $33\,870 \pm 180$ for the 2+2-year strategy and $19\,090 \pm 140$ for the continuous 4-year pointing. These totals are dominated by short-period Neptunes, super-Earths, and Earth-sized planets and should be interpreted as estimates of the photometrically accessible population within the assumptions of our framework.

For small planets in the HZ, the 2+2-year strategy gives the highest nominal yield, with $102 \pm 10$ expected detections, including 54.0 super-Earths, 37.5 Earth-sized planets, and 10.9 sub-Earths. The 3+1-year and continuous 4-year strategies give $85.2 \pm 9.2$ and $84.8 \pm 9.2$ expected detections, respectively. However, the uncertainties overlap, preventing the identification of a preferred strategy based on the HZ yield alone. The advantage of the 2+2-year configuration lies instead in combining two independent fields with 2-year baselines, thereby increasing sky coverage while preserving multi-year monitoring. When the threshold is increased to $\mathrm{S/N} \geq 10$, its HZ yield decreases to $60.9 \pm 7.8$ expected detections, including $18.3 \pm 4.3$ Earth-sized planets, showing that the result is not dominated solely by signals immediately above the fiducial threshold.

The three strategies therefore favor different scientific objectives. The 3+1-year scenario maximizes the total yield through its larger effective survey footprint, whereas the 2+2-year scenario combines broader, potentially multi-hemisphere coverage with two long-duration pointings. The continuous 4-year strategy provides the longest uninterrupted baseline and, for G-type hosts and planets with $0.75 \leq R_p < 2\,R_\oplus$, gives the largest expected yield: $21.0 \pm 4.6$ detections, compared with $18.6 \pm 4.3$ and $16.5 \pm 4.1$ for the 2+2-year and 3+1-year strategies, respectively.

M dwarfs dominate the Earth-sized and sub-Earth HZ yields because their small radii and short HZ periods favor transit detection. Many of these targets are nevertheless faint, particularly at $V \geq 14$\,mag, which may complicate radial-velocity follow-up. Moreover, their location in the HZ does not imply habitability, since stellar activity and high-energy irradiation may affect atmospheric retention and surface conditions. Super-Earth HZ detections are distributed more broadly across spectral types and peak at $V = 12$--$13$\,mag, making part of this population more accessible for follow-up.

Overall, these demographic projections show that PLATO can explore regions of exoplanet parameter space that remain poorly accessible to current surveys. By quantifying the expected total and HZ yields, outlining the main physical caveats, and identifying the observational challenges associated with different stellar populations, this study provides a quantitative basis for evaluating PLATO's observing strategies and planning future ground-based follow-up campaigns.

\begin{acknowledgements}
This work presents results from the European Space Agency (ESA) space mission PLATO. The PLATO payload, the PLATO Ground Segment and PLATO data processing are joint developments of ESA and the PLATO Mission Consortium (PMC). Funding for the PMC is provided at national levels, in particular by countries participating in the PLATO Multilateral Agreement (Austria, Belgium, Czech Republic, Denmark, France, Germany, Italy, Netherlands, Portugal, Spain, Sweden, Switzerland, Norway, and United Kingdom) and institutions from Brazil. Members of the PLATO Consortium can be found at \url{https://platomission.com/}. The ESA PLATO mission website is \url{https://www.cosmos.esa.int/plato}. We thank the teams working for PLATO for all their work. This publication makes use of The Data \& Analysis Center for Exoplanets (DACE), which is a facility based at the University of Geneva (CH) dedicated to extrasolar planets data visualization, exchange and analysis. DACE is a platform of the Swiss National Centre of Competence in Research (NCCR) PlanetS, federating the Swiss expertise in Exoplanet research. The DACE platform is available at \url{https://dace.unige.ch}. The plots shown in this work were generated using the \texttt{pubplotlib} package. We thank C.\,Dorne, T.\,Zingales, and B.\,Rojas-Ayala for their helpful comments and suggestions. We also thank the anonymous referee for constructive comments that improved the manuscript.
\end{acknowledgements}

\bibliographystyle{bibtex/aa}
\bibliography{reference}

\begin{appendix}
\setcounter{bottomnumber}{3}
\setcounter{totalnumber}{6}
\renewcommand{\bottomfraction}{0.9}
\nolinenumbers

\section{Supplementary tables and figures}

In this appendix, we provide supplementary tables and figures that support the core analyses presented in the main text. These include a detailed breakdown of the selected stellar sample in Table~\ref{tab:pic_sorting}, explicitly tabulated for reproducibility, as well as extended visual representations of the synthetic planetary populations and the resulting expected yield matrices. In Table~\ref{tab:pic_sorting}, the bottom row and rightmost column report totals across magnitude bins and spectral-type--mass-bin combinations, respectively. Spectral types are defined from $T_{\mathrm{eff}}$, whereas NGPPS populations are assigned independently according to the PIC stellar mass; consequently, some spectral-type--mass-bin combinations may appear non-standard, particularly near the adopted classification boundaries. Parameter combinations corresponding to completely empty subsamples are omitted for readability.

\begin{table*}[b!]
   \renewcommand{\arraystretch}{1.2}
   \centering
   \caption{Breakdown of the selected LOPS2 tPIC sample of 80\,157 dwarf stars by spectral type, apparent $V$ magnitude, and assigned NGPPS stellar-mass bin.}
   \label{tab:pic_sorting}
   \begin{tabular}{c c c c c c c c c c c c}
   \hline\hline
   & F type & \multicolumn{2}{c}{G type} & \multicolumn{4}{c}{K type} & \multicolumn{3}{c}{M type} & \\
   $V$ (mag) & $1.0\,M_\odot$ & $0.7\,M_\odot$ & $1.0\,M_\odot$ & $0.3\,M_\odot$ & $0.5\,M_\odot$ & $0.7\,M_\odot$ & $1.0\,M_\odot$ & $0.3\,M_\odot$ & $0.5\,M_\odot$ & $0.7\,M_\odot$ & Total \\
   \hline
   8  & 32 & 1 & 19 & 0 & 0 & 1 & 0 & 0 & 0 & 0 & 53 \\
   9  & 253 & 3 & 202 & 0 & 0 & 31 & 7 & 1 & 0 & 0 & 497 \\
   10 & 944 & 8 & 932 & 0 & 0 & 118 & 31 & 0 & 2 & 0 & 2035 \\
   11 & 3165 & 44 & 3562 & 0 & 4 & 494 & 130 & 0 & 11 & 0 & 7410 \\
   12 & 10\,076 & 161 & 14\,473 & 0 & 9 & 2146 & 551 & 8 & 61 & 4 & 27\,489 \\
   13 & 11\,030 & 196 & 18\,391 & 0 & 17 & 2796 & 871 & 27 & 166 & 35 & 33\,529 \\
   14 & 13 & 0 & 26 & 0 & 6 & 11 & 2 & 96 & 638 & 171 & 963 \\
   15 & 0 & 0 & 2 & 3 & 14 & 0 & 0 & 448 & 2357 & 762 & 3586 \\
   16 & 0 & 0 & 0 & 0 & 27 & 2 & 0 & 579 & 3143 & 844 & 4595 \\
   \hline
   Total & 25\,513 & 413 & 37\,607 & 3 & 77 & 5599 & 1592 & 1159 & 6378 & 1816 & 80\,157 \\
   \hline
   \end{tabular}
\end{table*}

\begin{figure*}[p!]
   \centering
   \begin{minipage}{\textwidth}
      \centering
      \includegraphics[width=0.85\textwidth]{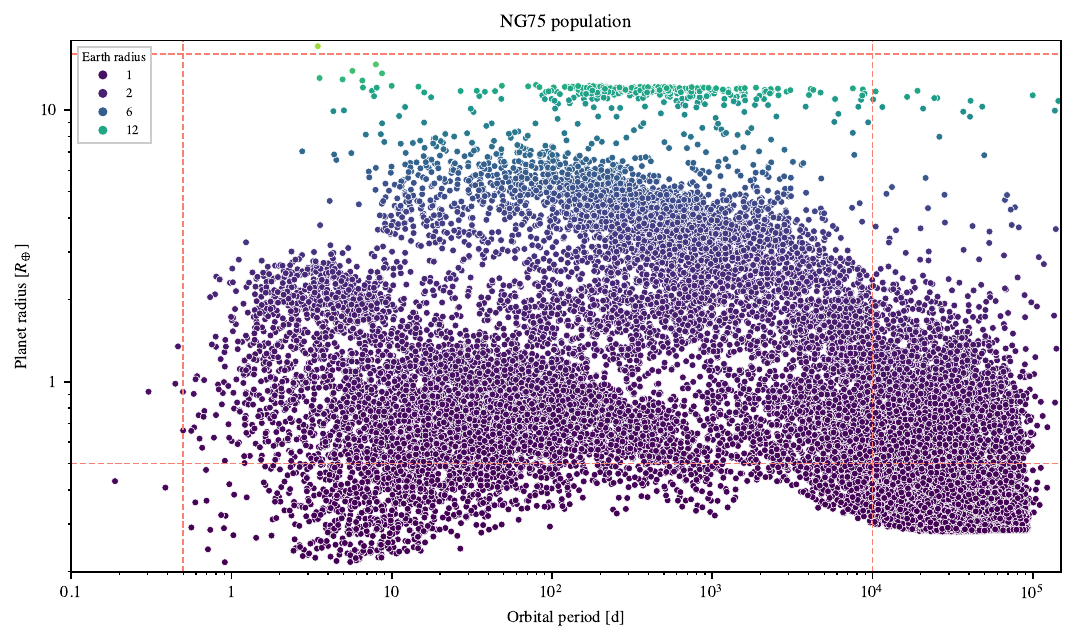}
      \caption{Radius--period distribution of the NG75 population. The red dotted box marks the parameter space adopted for the occurrence-rate calculation, $0.5$--$16\,R_{\oplus}$ and $0.5$--$10\,000$\,d.}
      \label{fig:ng75}
   \end{minipage}

   \bigskip
   \begin{minipage}[b]{0.48\textwidth}
      \centering
      \includegraphics[width=0.85\hsize]{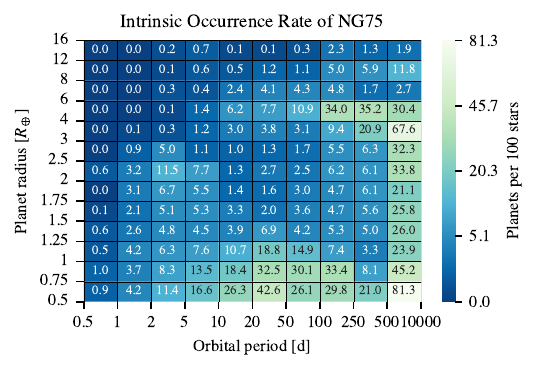}
      \medskip
      \includegraphics[width=0.85\hsize]{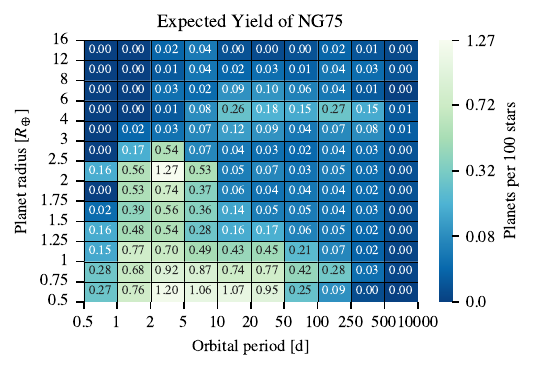}
      \caption{Top: Intrinsic occurrence-rate matrix, $\eta$, for NG75. Bottom: Corresponding expected-yield matrix, $y_{\mathrm{exp}}$, for a reference solar-like target and a 2-year observing window.}
      \label{fig:ng75matrices}
   \end{minipage}
   \hfill
   \begin{minipage}[b]{0.48\textwidth}
      \centering
      \includegraphics[width=0.88\hsize]{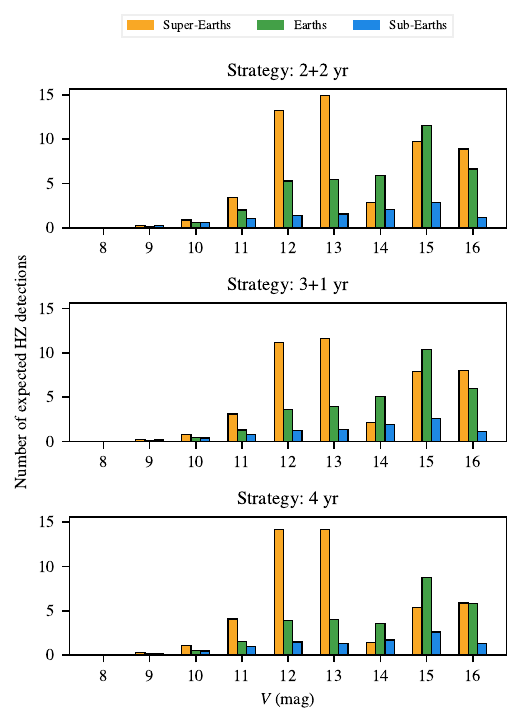}
      \caption{Expected detections of small HZ planets as a function of apparent $V$ magnitude for the three observing strategies.}
      \label{fig:hzyieldbymag}
   \end{minipage}
\end{figure*}

Figure~\ref{fig:ng75} shows the intrinsic radius--period distribution of the NG75 population, based on 1000 simulated systems around a $1.0\,M_{\odot}$ star with 50 initial embryos, evolved to 5\,Gyr. The red dotted box marks the parameter space adopted for the occurrence-rate calculation, $0.5$--$16\,R_{\oplus}$ and $0.5$--$10\,000$\,d. The radius limits exclude the smallest synthetic bodies, including residual embryos, and rare large-radius outliers, while the orbital-period range was deliberately kept broad to avoid imposing an a priori detectability-based cutoff, leaving detectability to be evaluated separately through the transit and $\mathrm{S/N}$ requirements. Figure~\ref{fig:ng75matrices} compares the intrinsic occurrence-rate matrix for NG75 with the expected-yield matrix on the same radius--period grid, which illustrates how PLATO's photometric and transit constraints filter the intrinsic planetary demographics. The expected-yield matrix is computed for a reference solar-like target with $M_\star=1.0\,M_{\odot}$, $R_\star=1.0\,R_{\odot}$, $V = 11$\,mag, $\mathrm{NSR}_{\mathrm{tot}} \approx 45$\,ppm in 1\,h, and a 2-year observing window. Both matrices are normalized by the 1000 simulated systems.

Figure~\ref{fig:hzyieldbymag} shows the magnitude distribution of small HZ detections, whose bimodal profile reflects the P5-to-P4 transition in Table~\ref{tab:pic_sorting}: a bright peak at $V = 12$--$13$\,mag dominated by FGK stars, a minimum at $V = 14$\,mag, and a faint peak at $V = 15$--$16$\,mag driven by M dwarfs. Earth-sized and sub-Earth HZ detections are shifted toward fainter magnitudes, mainly because of the contribution of low-mass stars. Figure~\ref{fig:hz_relfreq} normalizes the HZ yield by the number of observed targets in each bin for the three observing strategies, which isolates the per-star efficiency from target abundance. The largest values are generally found for low-mass M dwarfs, particularly in the bins associated with the $0.3$ and $0.5\,M_\odot$ synthetic populations, owing to their shorter HZ orbital periods, deeper transits, and higher geometric transit probabilities. Higher-mass bins may still contribute substantially to the absolute yield because they contain more observed targets, although their per-target contribution is generally lower.

\begin{figure*}[t!]
   \centering
   \includegraphics[width=0.72\textwidth]{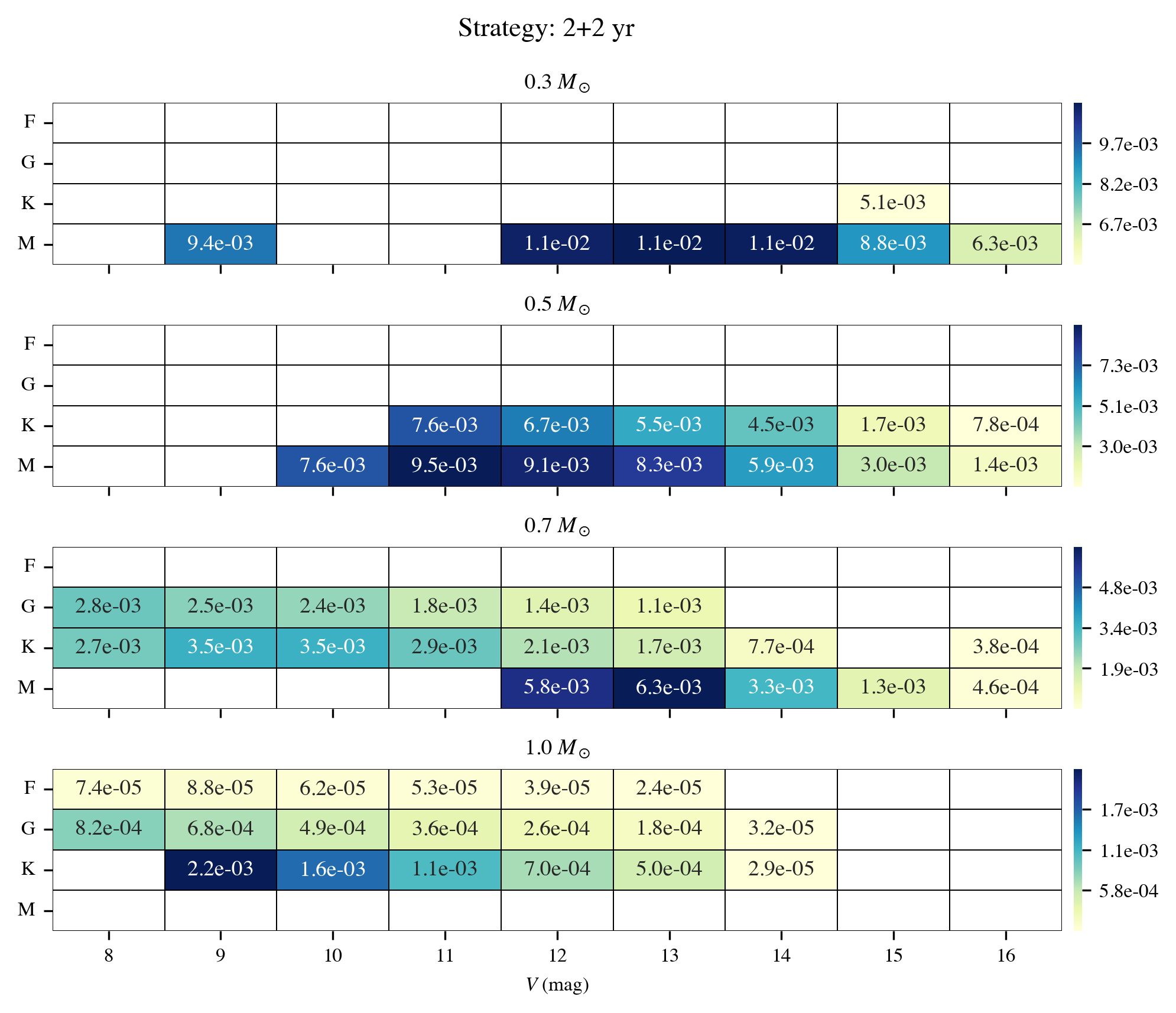}
   \medskip
   \includegraphics[width=0.72\textwidth]{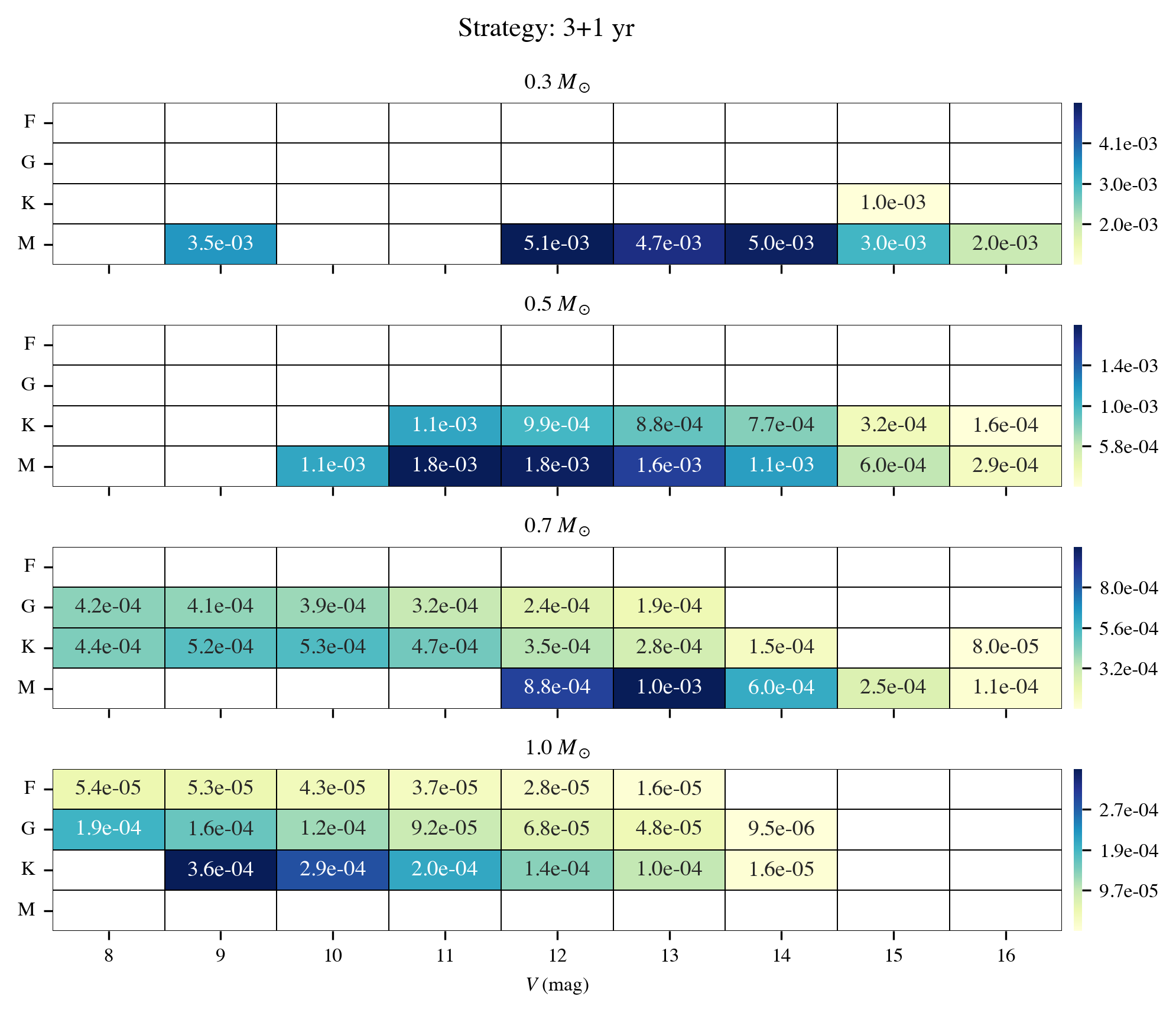}
   \caption{Expected small-planet detections in the HZ, normalized by the number of observed targets, for the 2+2-year (upper), 3+1-year (middle), and continuous 4-year (lower) strategies, as a function of apparent $V$ magnitude and spectral type. Each row corresponds to the NGPPS stellar-mass population assigned to the targets ($0.3$, $0.5$, $0.7$, and $1.0\,M_\odot$). Empty cells are either unpopulated or have no positive predicted yield. Because the color scale is defined separately for each stellar-mass row, the numerical annotations should be used for comparisons across mass bins.}
   \label{fig:hz_relfreq}
\end{figure*}

\begin{figure*}[t!]
   \centering
   \includegraphics[width=0.72\textwidth]{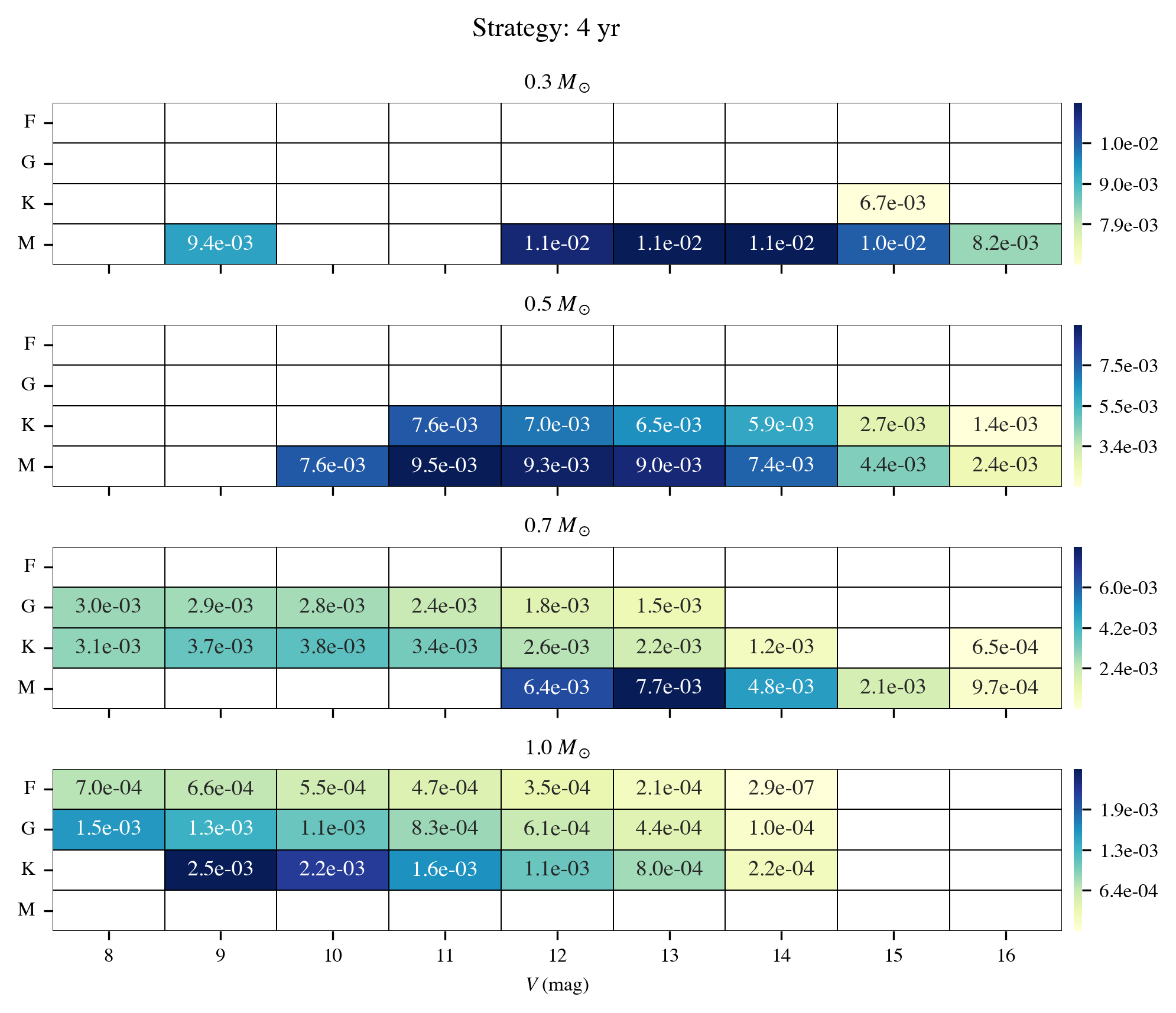}
   \addtocounter{figure}{-1}
   \caption{continued.}
\end{figure*}

\end{appendix}

\end{document}